\documentclass{article}

\usepackage{microtype}
\usepackage{graphicx}
\usepackage{booktabs}
\usepackage{amsmath}
\usepackage{amssymb}
\usepackage{xcolor}
\PassOptionsToPackage{hyphens}{url} %
\usepackage{hyperref}

\usepackage[accepted]{mlsys2025}

\makeatletter
\let\algorithmic\@undefined
\let\endalgorithmic\@undefined
\let\algorithmiccomment\@undefined
\makeatother
\usepackage{algpseudocode}

\usepackage{nicefrac}
\usepackage{xspace}
\usepackage[capitalize,noabbrev]{cleveref}
\usepackage{tcolorbox}
\usepackage{pifont}
\usepackage{bbding}
\usepackage{soul}
\usepackage{enumitem}
\setlist{itemsep=0pt, parsep=0pt} %
\usepackage{float}
\usepackage{wrapfig}
\usepackage{multirow}
\usepackage{tikz}
\usepackage{tabularray}
\usepackage[normalem]{ulem}
\usepackage{array}

\newcommand{\pname}{NexKV\xspace}

\algrenewcommand{\algorithmiccomment}[1]{\hspace{4pt}\textcolor{blue}{// #1}}

\begin{document}
\raggedbottom
\setlength{\textfloatsep}{4pt plus 2pt minus 2pt}
\setlength{\floatsep}{6pt plus 2pt minus 2pt}

\crefformat{section}{\S#2#1#3}
\crefformat{subsection}{\S#2#1#3}
\crefformat{subsubsection}{\S#2#1#3}
\crefname{figure}{Figure}{Figures}
\crefname{table}{Table}{Tables}
\crefname{algorithm}{Algorithm}{Algorithms}
\crefname{theorem}{CAP}{Capabilities}

\twocolumn[
\mlsystitle{NexKV: Cost-Efficient Long-Context LLM Serving with SmartNIC-Based Context Memory Storage}

\begin{mlsysauthorlist}
\mlsysauthor{Benjamin Reidys}{uiuc}
\mlsysauthor{Shaobo Li}{uiuc}
\mlsysauthor{Yirui Eric Zhou}{uiuc}
\mlsysauthor{Jian Huang}{uiuc}
\end{mlsysauthorlist}

\mlsysaffiliation{uiuc}{University of Illinois Urbana-Champaign}

\vskip 0.3in

\begin{abstract}
As the large language model (LLM) inference has been increasing its context window to improve the service quality, it causes context memory explosion.
To overcome this challenge, the industry recently proposed a context memory storage architecture upon SmartNIC-managed JBOF (S-JBOF), which expands the memory of compute nodes with scalable remote storage via networking technologies like RDMA.
However, managing the context of LLM inference across the tiered memory/storage stack (i.e., GPU memory, CPU memory, and JBOF) is not easy, it requires scalable context management and fast token retrieval.
In this paper, we develop \pname{}, an end-to-end context memory storage system based on the SmartNIC-managed JBOF architecture.
\pname{} utilizes SmartNIC to manage context segments on the flash array in JBOF.
To best utilize the precious hardware resources on SmartNIC, \pname{} proposes a new indexing scheme that combines a radix tree with hash tables, which can achieve both fast lookup and space efficiency.
To overcome the network bandwidth bottleneck between the compute node and JBOF, \pname{} develops a bandwidth-aware selective retrieval mechanism.
It uses embedded CPU cores on SmartNIC to identify the most relevant tokens in the remote storage for an inference request, which enables fast token retrieval with minimal impact on the output quality.
We implement \pname{} on a BlueField-2 SmartNIC with an associated JBOF setting.
Our experiments on H100 GPU servers show that \pname{} achieves up to 6.6$\times$ improvement in time-to-first-token (TTFT) over full-context retrieval with negligible impact on the output quality.
\end{abstract}
]

{\let\thefootnote\relax\footnotetext{\hspace*{-\footnotesep}\textsuperscript{1}University of Illinois Urbana-Champaign.}}

\section{Introduction}
\label{sec:intro}

Long-context workloads are increasingly common in large language model (LLM) serving.
For instance, a document analysis request can exceed 100K input tokens. Agentic workflows accumulate hundreds of thousands of tokens over many turns as model outputs and tool-call results are added to the context~\cite{react,agentic_costs,token_usage}.
LLMs have also expanded their context windows by orders of magnitude~\cite{epoch_ai_context,gemini1.5}.
These requests often reuse the same prefix, such as conversation history carried into later turns. To avoid recomputing these shared prefixes, serving systems retain the key and value (KV) vectors the model computes for each token~\cite{cachedattention,mooncake}.
We refer to these retained KV vectors as context memory.
As the KV vectors of one 128K-token context can occupy tens of GB of memory~\cite{qwen3,mistral_small,gemma_3}, and production clusters retain many such contexts concurrently, 
context memory scales with both context length and the number of retained contexts.

Yet GPU servers have limited local capacity for this growing context memory.
Each GPU has only tens to low hundreds of GB of high-bandwidth memory (HBM)~\cite{h100,gb300}, mostly occupied by model weights and active requests' KV vectors.
Host DRAM and local SSDs add capacity, but only as far as DIMM slots and PCIe lanes allow~\cite{dram_memory_wall}.
Pooling the DRAM and SSDs of multiple serving nodes into a cluster-wide cache extends this further~\mbox{\cite{mooncake,dynamo_kvbm,sglang_hicache}}, but the aggregated capacity is still limited by the number of GPU servers, and each server must host and manage its share of the distributed cache.

Modern datacenters have decoupled storage from compute, using dedicated storage servers whose capacity scales independently of compute nodes~\mbox{\cite{pan2021facebook}}.
Production LLM serving increasingly keeps context memory in such a dedicated storage cluster, which compute nodes can access over the network~\mbox{\cite{fireflyer}}.
Recently, 
industry has pushed the storage side further with the SmartNIC-managed just-a-bunch-of-flash (S-JBOF) architecture~\mbox{\cite{cmx}},
in which a SmartNIC replaces the storage server's host CPU and DRAM to manage an array of SSDs at lower cost per TB~\mbox{\cite{gimbal,leed}}.

However, network bandwidth between compute nodes and the S-JBOF is far lower than local memory or storage bandwidth, so serving contexts from remote storage must utilize the bandwidth efficiently.
Existing systems retrieve a request's full prior context~\cite{mooncake,dynamo_kvbm}, tens of GB of KV vectors that must reach the compute node before inference can use them.
Our study shows that full-context retrieval incurs up to a 6$\times$ increase in time-to-first-token (TTFT) compared with serving the same request with KV vectors in HBM (see \S\ref{subsec:motiv_bandwidth}). 
Compression and quantization~\cite{zipllm,cachegen} can reduce the transferred volume, but not enough to overcome this bottleneck for long contexts~\cite{shadowserve}.

Selective retrieval is another way to reduce network traffic~\cite{quest,magicpig,infinigen}.
Because attention is typically sparse~\cite{quest,h2o,streamingllm}, fetching only the KV vectors that contribute most to the output largely preserves quality.
These methods identify those vectors on the compute node's CPUs or GPUs by scoring the request's query vectors against compact scoring metadata summarizing the stored context.
With remote storage, however, this metadata, often tens of GB, must either occupy scarce compute node memory or, before each retrieval, cross the network and consume the bandwidth that selective retrieval aims to save.

In this paper, we develop \pname{}, a SmartNIC-based end-to-end context memory storage system built on the S-JBOF architecture for cost-efficient long-context LLM serving.
Since the SmartNIC already sits on the data path between the network and the flash, \pname{} moves both context management and scoring from compute nodes to the SmartNIC, using its compute resources and direct access to flash.
It stores the unmodified KV vectors and their scoring metadata in S-JBOF flash, and uses the SmartNIC to score the context locally and send the selected KV data to the compute node.
This avoids metadata transfers during retrieval and reduces KV traffic on the inference critical path.

\uline{First, \pname{} proposes a new SmartNIC-based context storage management system (\S\ref{subsec:contextstorage}).}
Existing systems index and manage context on compute nodes, treating remote storage as a passive block service~\cite{cmx,dynamo_kvbm}. 
Moving this management to the SmartNIC requires indexing petabytes of context with limited DRAM, supporting fast lookups on embedded cores, and organizing data for efficient SSD access.
To meet these requirements, \pname{} groups KV vectors and scoring metadata for a span of tokens into \emph{context segments}. 
This reduces index entries and co-locates KV data with scoring metadata, allowing one lookup to locate both.
To enable efficient context lookup, \pname{} uses a \emph{hybrid index} whose structure aligns with how contexts are shared.
It compresses long unbranched paths in a radix tree and uses hash tables for fast child lookups where shared prefixes branch into different suffixes.

\uline{Second, \pname{} uses bandwidth-aware selective retrieval to address network bottlenecks while preserving output quality (\S\ref{subsec:adaptivepref}).}
Because concurrent requests share network bandwidth, \pname{} must determine each request’s bandwidth share.
Retrieving too much context can delay KV delivery and stall the GPU, while retrieving too little can leave bandwidth unused and omit relevant context, potentially degrading output quality.
\pname{} computes this share with Bandwidth Demand Trackers on the host and S-JBOF.
They estimate the minimum bandwidth to allow full overlap of the context transfer and inference computation, using the request's context length and number of new tokens.
The trackers divide their link bandwidth among concurrent requests using demand-weighted fair sharing and coordinate to set the request’s retrieval budget.

Within this budget, \pname{} selects the most important context to preserve output quality. 
To fit scoring on the SmartNIC’s limited compute resources, \pname{} scores KV pages, fixed-size groups of tokens within a segment, using compact per-page summaries rather than scoring individual tokens. It further reduces computation by pooling query vectors across tokens and heads, avoiding repeated scoring for each token and head while preserving output quality.

\uline{Finally, \pname{} exposes a unified context storage interface that requires minimal changes to existing serving engines (\S\ref{subsec:api}).}
Through this interface, serving engines can flexibly store, retrieve, and delete context, while \pname{} handles remote storage management and selective retrieval.

We implement \pname{} in $\sim$18K lines of C++ on a BlueField-2 SmartNIC~\cite{bf2} with four NVMe SSDs and integrate it with vLLM~\cite{vllm}.
Our experiments on H100 servers with three models show up to a 6.6$\times$ TTFT speedup over full-context retrieval. 
\pname{} preserves output quality within 5.7 percentage points of full-context inference at its minimum retrieval budget.
\pname{} also increases serving throughput by up to 2.7$\times$ over GPU-only serving and is more cost-efficient than DRAM for context storage.

In summary, we make the following contributions:
\begin{itemize}[topsep=0pt,partopsep=0pt,leftmargin=*]
\item We propose \pname{}, an end-to-end SmartNIC-based context memory storage system for cost-efficient LLM serving. %
\item We build a SmartNIC-based context storage management system that can manage up to petabyte-scale context data within the limited SmartNIC resources.
\item We develop bandwidth-aware selective retrieval on the SmartNIC to address the network bottleneck by selecting the relevant context within the available bandwidth.
\item We implement \pname{} using a BlueField-2 and demonstrate its benefits for TTFT, throughput, and cost efficiency. 
\end{itemize}

\section{Background and Motivation}
\label{sec:motiv}

\subsection{LLM Inference and KV Caching}
\label{subsec:back_llm_inference}

Large language models (LLMs) stack transformer layers built around self-attention~\cite{attentionisallyouneed}.
At each layer, every token is projected into query (\emph{Q}), key (\emph{K}), and value (\emph{V}) vectors.
Dot products of a token's \emph{Q} vector with the \emph{K} vectors of itself and all prior tokens score their relevance. The normalized scores weight those tokens' \emph{V} vectors, so the most relevant tokens contribute the most to the output.
Each output token therefore requires the \emph{K} and \emph{V} vectors of all prior tokens, so serving systems cache them in GPU memory to avoid recomputing them every step.
With this cache, inference runs in two phases~\cite{pope2023efficiently,splitwise}: \emph{prefill} processes all input tokens in parallel to produce their KV vectors, and \emph{decode} generates output tokens and their KV vectors one at a time.
The KV cache can also outlive its request, since a token's KV vectors depend only on the tokens before it.
Any later request sharing the same prefix can reuse them and skip prefill for those tokens~\cite{cachedattention,pagedattention}.

\emph{Context memory}, the retained KV vectors, grows linearly with the number of retained contexts and their lengths.
For a model with $L$ layers, $H_{kv}$ KV heads, and head dimension $d$, each token contributes one \emph{K} and one \emph{V} vector per layer and KV head, $2 \times L \times H_{kv} \times d$ half-precision (2-byte) elements.
Current models shrink this footprint with grouped-query attention (GQA)~\cite{gqa}, which shares each KV head across several query heads.
Even so, a typical model such as Qwen3-30B-A3B~\cite{qwen3} (48 layers, 4 KV heads for 32 query heads, and head dimension 128) needs 96 KB per token, so a 128K-token context already occupies $\sim$12 GB.
Production clusters serve billions of requests daily~\cite{mooncake,openai-requests,google-tokens,microsoft-tokens}, so retaining even a fraction of their contexts requires substantial memory and storage capacity.

\subsection{Scaling Context Memory}
\label{subsec:back_smartnic_jbof}

Compute nodes have limited local memory and storage for this growing context memory.
GPU HBM holds only tens to a few hundred GB per device~\cite{gb300}, bounded by the GPU package~\cite{gpu_memory_wall}. 
Model weights and in-flight requests' KV vectors occupy most of it, leaving little for cached context. 
Host DRAM and local SSDs add capacity, but DRAM is limited by DIMM slots, and SSDs by chassis space and available PCIe lanes~\cite{gb200-continuum,dgxh100,dram_memory_wall}.
Context memory demand now far exceeds this local capacity~\cite{mooncake,cmx}.

\begin{figure}[t]
\centering
\includegraphics[width=0.62\linewidth]{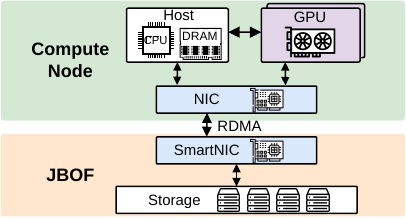}
    \vspace{-3ex}
    \caption{Architecture of the SmartNIC-managed JBOF.}
    \label{fig:context_memory_tier}
\end{figure}

\begin{figure}[t]
\centering
\includegraphics[width=0.63\linewidth]{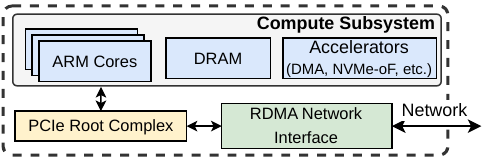}
    \vspace{-2.7ex}
    \caption{SmartNIC architecture.}
    \label{fig:smartnic}
\end{figure}

Existing approaches instead reduce how much context memory is stored.
Quantization~\cite{kivi,kvquant} stores KV vectors at reduced precision, shrinking the footprint 4--8$\times$~\cite{kitty,rotatekv} before output quality suffers, but a bounded reduction cannot offset unbounded context growth~\cite{epoch_ai_context}.
Token eviction discards the KV vectors with the lowest attention scores~\cite{h2o,streamingllm,snapkv}, but a later request that needs them must recompute them or lose output quality~\cite{scbench}.

Modern datacenters have already separated compute from storage.
Compute nodes access the shared pool of dedicated storage nodes, which can scale independently of the compute nodes, over the network.
Serving systems such as Mooncake~\mbox{\cite{mooncake}} and DeepSeek~\mbox{\cite{deepseek3fs,fireflyer}} already retain context data on such disaggregated storage.
In this setting, a compute node uses HBM for active requests and host DRAM as a staging buffer, while context memory is primarily retained in the shared remote storage.

Industry has proposed building this tier using SmartNIC-managed just-a-bunch-of-flash (S-JBOF)~\cite{cmx}.
An S-JBOF is a storage enclosure that holds petabytes of flash, and compute nodes access it over the network via a SmartNIC (Figure~\ref{fig:context_memory_tier}). 
The SmartNIC replaces the host CPU and DRAM of a conventional storage server, delivering the same capacity at lower cost~\cite{gimbal,leed,scalio}.
With its embedded ARM cores and limited DRAM (16--128~GB), it manages the attached flash directly and serves requests over the network (Figure~\ref{fig:smartnic}).

\subsection{The Bandwidth Bottleneck}
\label{subsec:motiv_bandwidth}

Although the S-JBOF can scale context memory capacity cost-efficiently, retrieving stored context is limited by network bandwidth.
Reusing context stored in the S-JBOF places its transfer to the compute node on the inference critical path. Worse, existing systems retrieve the full context over the network, typically the lowest-bandwidth link on the data path~\cite{mooncake,lmcache}.

\begin{figure}[t]
    \centering
    \includegraphics[width=0.85\linewidth]{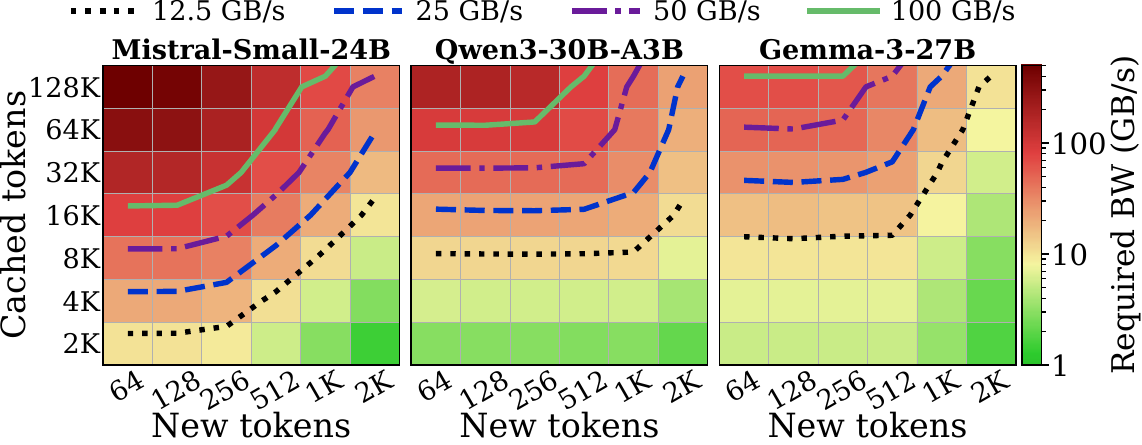}
    \vspace{-2.9ex}
    \caption{Per-GPU bandwidth required for stall-free inference.}
    \label{fig:kv_bandwidth_heatmap}
\end{figure}

To avoid GPU stalls, each layer's KV vectors must arrive within the \emph{compute slack}, the time the GPU spends computing the previous layer, so the required bandwidth is the per-layer KV size divided by this slack.
Figure~\ref{fig:kv_bandwidth_heatmap} shows this bandwidth per GPU by new and cached token counts for one request under two-way tensor parallelism on three models (see \S\ref{subsec:evalsetup}).
More cached tokens increase the per-layer KV to transfer, whereas more new tokens increase the prefill computation, providing more time to overlap the transfer.
At 64K cached tokens and 128 new tokens, Mistral-Small-24B~\cite{mistral_small} and Qwen3-30B-A3B require 298 GB/s and 91 GB/s, respectively.
Even Gemma-3-27B~\cite{gemma_3}, which attends over the full context at only one in six layers, still needs 50 GB/s.

State-of-the-art NIC bandwidth ranges from 12.5 to 100 GB/s (100--800 Gbps), often insufficient to meet this demand.
Each line in Figure~\ref{fig:kv_bandwidth_heatmap} marks one of these bandwidths, below which that NIC serves requests without stalling the GPU.
While approaches such as compression and quantization have been proposed to reduce network traffic~\cite{zipllm,cachegen}, they consume extra GPU computation and often provide insufficient reduction for long contexts~\cite{shadowserve}. 

\begin{figure}[t]
    \centering
    \includegraphics[width=0.7\linewidth]{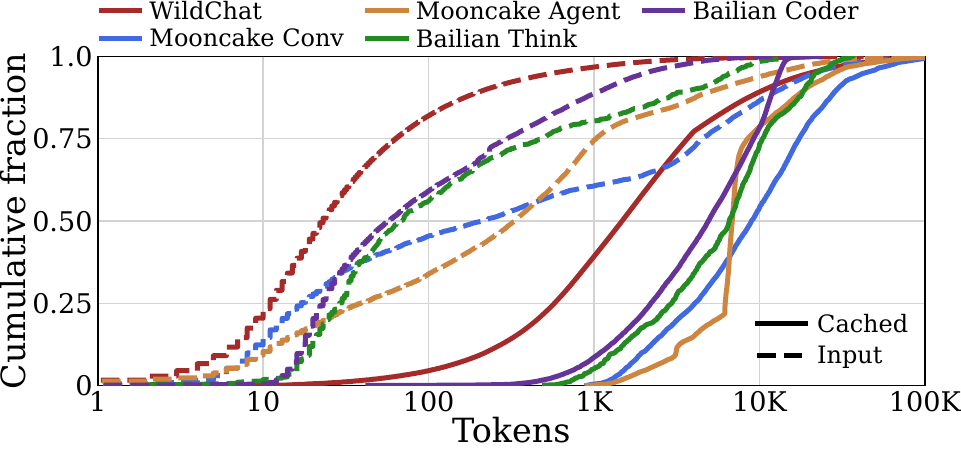}
    \vspace{-3.4ex}
    \caption{CDF of input tokens vs cached tokens per request.}
    \label{fig:new_vs_context_cdf}
\end{figure}

Production requests typically have thousands to tens of thousands of cached tokens but only tens to low hundreds of new tokens (Figure~\ref{fig:new_vs_context_cdf})~\cite{wildchat,qwen_bailian,mooncake}, leaving little compute to hide the transfer and placing these requests in the bandwidth-bound region.
The bottleneck worsens as concurrent requests share the link. 

\subsection{SmartNIC-Based Context Storage}
\label{subsec:motiv_selective_retrieval}

Selective retrieval, developed to reduce GPU memory traffic~\cite{quest,magicpig,infinigen,impress,retrievalattention}, can also reduce network traffic by transferring only each request's most relevant KV vectors.
Like token eviction, it exploits attention sparsity, where most attention weight falls on a fraction of the context~\cite{quest,h2o,streamingllm}.
However, it preserves the full context, so each request can retrieve its most important KV vectors rather than lose them.
To identify them without computing full attention, these methods summarize stored context into scoring metadata (e.g., key summaries or a nearest-neighbor index) and rank tokens by scoring the request's query vectors against it.

\noindent
\textbf{Why SmartNIC-based?}
Existing methods score on the compute node's CPUs or GPUs~\cite{retrievalattention,quest}, so the scoring metadata must be available there even when KV vectors are offloaded to remote storage.
This metadata grows with context length to tens of GB, and keeping it on the compute node consumes memory that could otherwise cache frequently reused context.
Offloading it as well forces the compute node to fetch it before scoring, adding a round trip and heavy traffic to the constrained link.

With its own compute and direct access to flash, the SmartNIC can instead score at the storage side (\S\ref{subsec:back_smartnic_jbof}).
The metadata then stays in the S-JBOF’s flash, and only the request's query vectors, typically a few megabytes, cross the network for scoring.
This requires building context storage management and scoring from scratch within the SmartNIC's limited memory and compute: no existing S-JBOF integration manages storage on the SmartNIC~\cite{dynamo_kvbm}, and current scoring methods assume host-class compute.

\section{Design and Implementation}
\label{sec:design}

Building a SmartNIC-based context management system from scratch presents several challenges:

\begingroup\setlength{\parskip}{0pt} %
\noindent
\textbf{Constrained SmartNIC compute.}
Scoring and index lookups lie on the inference critical path yet run on the SmartNIC's embedded cores, orders of magnitude slower than GPUs and host CPUs, so both should be lightweight. %

\noindent
\textbf{Efficient context indexing.}
The SmartNIC has only 16--128 GB of DRAM, shared with scoring state and transfer buffers, for indexing petabytes of context, so the index should be compact enough to fit in DRAM.

\noindent
\textbf{Saturating SSD bandwidth.}
A poor data layout or too fine a selection granularity can fragment reads into small, IOPS-bound I/Os. \pname{} should keep I/Os large enough to saturate the aggregate throughput of the S-JBOF's SSDs.

\noindent
\textbf{Preserving output quality.}
Retrieving the wrong subset can degrade output quality, so scoring should identify the most relevant context within the available bandwidth.

\noindent
\textbf{Integration into serving systems.}
Serving systems vary in how they manage context, so \pname{} should integrate into any serving system without constraining context management.
\par\endgroup

\subsection{System Overview}
\label{subsec:overview}

\begin{figure}[t]
    \centering
    \includegraphics[trim=0 0 0 2ex,clip,width=0.85\linewidth]{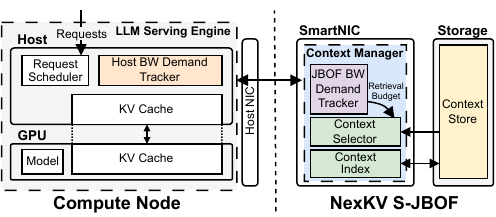}
    \vspace{-3.3ex}
    \caption{System overview of \pname{}. } 
    \label{fig:design_overview}
\end{figure}

Figure~\ref{fig:design_overview} shows the \pname{} architecture. \pname{} extends the compute node’s local prefix cache with an S-JBOF tier that stores evicted KV data and scoring metadata. 
Its design spans the SSDs, the SmartNIC, and the compute node.

On the SSDs, the \emph{Context Store} groups KV data and scoring metadata into \emph{context segments} to cut index entries, striping segments across SSDs for aggregate bandwidth (\S\ref{subsubsec:layout}). 

The SmartNIC’s \emph{Context Manager} handles indexing and selective retrieval. 
Its Context Index maps each request’s context to its segments with a hybrid of a path-compressed radix tree and hash-table child lookups, for fast lookups and a compact index (\S\ref{subsubsec:indexing}).
To preserve output quality without stalling the GPU, \pname{} adapts how much context it retrieves to each request’s available bandwidth. 
The Host and JBOF Bandwidth Demand Trackers record the demands of requests sharing the compute node’s and S-JBOF’s links and coordinate to set each request’s retrieval budget (\S\ref{subsubsec:onlinebudget}).
Within the budget, the Context Selector scores the request's query vectors against the metadata, selecting the most relevant KV pages to stream to the GPU (\S\ref{subsubsec:scoring}).

On compute nodes, \pname{} integrates with the serving engine via a unified store, retrieve, and delete interface (\S\ref{subsec:api}). 

\vspace{-0.5ex}
\subsection{SmartNIC-based Context Storage Management}
\label{subsec:contextstorage}
\vspace{-0.5ex}

\subsubsection{Context Store}
\label{subsubsec:layout}

\begin{figure}[t]
    \centering
    \includegraphics[trim=0 0ex 0ex 0.4ex,clip,width=0.7\linewidth]{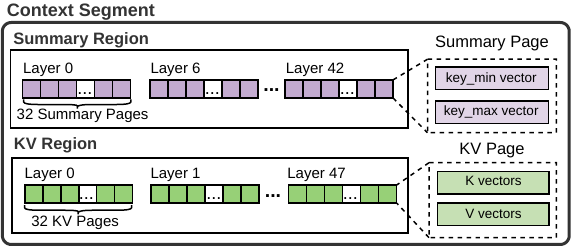}
    \vspace{-3ex}
    \caption{Context segment storage layout.}
    \label{fig:context-segment-layout}
\end{figure}

Serving engines divide the KV cache into blocks, typically 16 tokens, for fine-grained allocation and prefix sharing~\cite{vllm}.
A petabyte of flash holds $\sim$636 million such blocks for Qwen3-30B-A3B, making per-block management challenging within the SmartNIC's DRAM.

\noindent
\textul{Context segment structure.}
The \emph{context segment} is \pname{}'s unit of storage allocation, indexing, and prefix sharing.
Each contains a KV region, storing the K and V vectors of its fixed-size pages, and a summary region, holding each page's scoring metadata (Figure~\ref{fig:context-segment-layout}).
Co-locating the two regions avoids the DRAM cost of a separate metadata index and lets the SmartNIC score and retrieve data in one lookup.
Data in each region are grouped by layer, matching the access order. %

\noindent
\textul{Context segment size.}
Larger segments reduce index entries but may duplicate shared prefixes, while smaller segments allow finer-grained sharing but require more entries.
On production traces~\cite{qwen_bailian}, duplication wastes at most 1.1\% of storage at 128-token segments but 6--14\% at 2048, while the index shrinks proportionally (Appendix~\ref{app:segsize}).
We choose 512-token segments, which balance duplication and index size: at most 3.1\% waste and $\sim$20 million segments per petabyte, manageable for the SmartNIC to index. 

\noindent
\textul{Placement of context segments onto the S-JBOF.}
\pname{} stripes segments across the S-JBOF's SSDs to use their aggregate bandwidth. It merges the SSDs into one address space and assigns consecutive 1 MB chunks round-robin, so every segment spans multiple SSDs, while the 1 MB chunk size keeps the SSDs bandwidth-bound rather than IOPS-bound.
Because placement is deterministic, \pname{} translates addresses arithmetically without a per-chunk map.

\vspace{-0.8ex}
\subsubsection{Context Segment Indexing}
\label{subsubsec:indexing}
\vspace{-0.8ex}

\begin{figure}[t]
    \centering
    \includegraphics[trim=0 0 0 0.6ex,clip,width=0.80\linewidth]{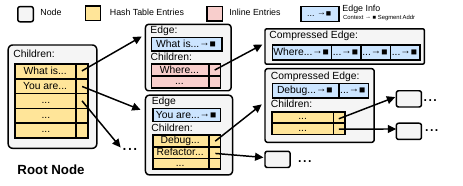}
    \vspace{-3.8ex}
    \caption{Context segment indexing layout.}
    \label{fig:radix_tree}
\end{figure}

\noindent
\textul{Context index structure.} The index should resolve a request's hundreds to thousands of segments quickly, before scoring and retrieval begin, and fit in the SmartNIC's DRAM.
A conventional radix tree or hash table cannot satisfy both requirements at once,
because contexts share prefixes unevenly: the segment ending a shared prefix may branch into thousands of continuations, while later segments form long, unbranched chains.
A hash table resolves many children quickly but needs one lookup per chained segment, whereas a radix tree compresses chains but searches childrens slowly.

\pname{} therefore combines a radix tree with hash-based child lookups into a hybrid index, shown in Figure~\ref{fig:radix_tree}.
In this radix tree, paths from the root represent sequences of segments.
Contexts share the path for their common prefix and branch where their segments differ.
\pname{} collapses each unbranched chain into one edge, so a chain resolves in one lookup.
Each segment is keyed by the serving engine's chained hash of its last block, a hash that encodes the prefix up to that block, and each edge stores its segments' JBOF addresses.

Appendix~\ref{app:index} shows the node and edge entry layout.
Each node fits into a 64-byte cache line and stores up to two child entries inline, avoiding a hash table at low fanout.
At high-fanout nodes, \pname{} uses a hash table for $O(1)$ lookups with per-child reader-writer locks for concurrency.
Each node tracks a reference count for safe sharing and eviction.

\noindent
\textul{Index performance.}
Table~\ref{tab:index_perf} reports the index's lookup counts per request and memory footprint on production and synthetic traces.
\pname{}'s index reduces lookups by up to 9.8$\times$ over a radix tree, which scans thousands of children at high-fanout nodes, and by up to 46.8$\times$ over a hash table, whose per-segment lookups grow with context length.
The index's footprint is at most 1.6 GB per PB of context, shrinking with more prefix sharing and path compression. 

\begin{table}[t]
\centering
\scriptsize
\setlength{\tabcolsep}{5pt}
\renewcommand{\arraystretch}{0.90}
\setlength{\aboverulesep}{0.3ex}
\setlength{\belowrulesep}{0.3ex}

\vspace{-3.5ex}
\caption{\pname{}'s index performance (HT: hash table, RT: radix tree).}
\label{tab:index_perf}

\begin{tabular}{lcc*{2}{w{c}{3em}}c}
\toprule
\textbf{Trace} & \textbf{Med. ctx} & \textbf{Lookups} & \multicolumn{2}{c}{\textbf{Lookup reduction}} & \textbf{Memory} \\
\cmidrule(lr){4-5}
 & \textbf{(tokens)} & \textbf{/ req} & \textbf{vs HT} & \textbf{vs RT} & \textbf{(GB/PB)} \\
\midrule
Mooncake conv & 8,352 & 1.6 & 1.0$\times$  & 8.8$\times$ & 1.56 \\
Mooncake tool & 6,476 & 1.5 & 1.1$\times$  & 9.8$\times$ & 1.60 \\
Qwen coder    & 8,018 & 4.3 & 2.1$\times$  & 4.4$\times$ & 0.91 \\
Qwen thinking   & 3,684 & 2.4 & 3.2$\times$  & 7.1$\times$ & 0.71 \\
Synthetic     & 64K   & 4.1 & 46.8$\times$ & 3.8$\times$ & 0.36 \\
\bottomrule
\end{tabular}
\end{table}

\vspace{-0.8ex}
\subsubsection{Storage Operations}
\label{subsubsec:ops}
\vspace{-0.7ex}

\noindent
\textul{Read.}
To read a context, the Context Manager resolves its chained hashes to segment base addresses with one index walk and reads each segment’s contiguous summary pages in a single I/O for scoring.
Because KV data are grouped by layer, it then computes each selected page's SSD address from the segment base address, layer, and page number and streams the pages to the GPU.

\noindent
\textul{Write.}
To store a context, the Context Manager finds its already-stored segments and increments their reference counts. For new suffixes, it allocates segments from the free list (Appendix~\ref{app:space}), writes their KV data and scoring metadata, and updates the index.
The update allocates a hash table when a node exceeds its two inline child slots and splits a compressed edge where the new context diverges.

\noindent
\textul{Delete.}
To delete a context, the Context Manager walks its index path, decrementing reference counts, removes nodes whose count reaches zero, frees their segments, and merges any node left with a single child into a compressed edge.

\vspace{-0.5ex}
\subsection{Bandwidth-Aware Selective Retrieval}
\label{subsec:adaptivepref}
\vspace{-0.5ex}

\pname{}’s selective retrieval aims to preserve output quality without delaying GPU computation: retrieving too much can oversubscribe the link and stall the GPU, while too little can leave bandwidth unused and omit important context.
How much the link can deliver in time for each request depends on the requests sharing the compute node and S-JBOF links, so no fixed retrieval fraction suffices. \pname{} instead adapts retrieval to each request’s available bandwidth.
It determines each request’s bandwidth demand and derives its retrieval budget (\S\ref{subsubsec:onlinebudget}), then selects the most relevant KV pages within that budget with lightweight scoring (\S\ref{subsubsec:scoring}).

\vspace{-0.5ex}
\subsubsection{Quantifying the Available Network Bandwidth}
\label{subsubsec:onlinebudget}
\vspace{-0.5ex}

\pname{} computes each request's retrieval budget, the fraction of its remotely stored KV pages to fetch, under contention at both the compute node and the S-JBOF (Algorithm~\ref{alg:budget}).
\pname{} profiles the compute slack offline, once per model--GPU pair, over new-input and cached-context token counts, and stores the results in a lookup table.
A request's bandwidth demand is the size of one layer's remotely stored KV pages divided by its profiled slack (Lines 2--3). The Host and JBOF Bandwidth Demand Trackers record this demand.
Each tracker divides its link bandwidth among the requests sharing it in proportion to their demands (Lines 4--5). The Host Tracker considers all requests on the compute node's link, including those to other S-JBOFs, and the JBOF Tracker all requests on the S-JBOF's link, including those from other compute nodes.
Because the trackers' shares can differ, the Host Tracker sends its share with the request and the JBOF Tracker takes the minimum (Line 6), so neither link is oversubscribed.
Dividing this share by the demand yields the budget (Line 7), with 1.0 meaning full retrieval.
\pname{} adjusts budgets near the extremes (Lines 8--11). Above 0.95 it rounds up to 1.0, since the small transfer savings do not justify the scoring overhead. Below a user-configurable floor (0.1 by default) it rounds up to the floor, because retrieving too few pages can degrade output quality.
Operators can set the floor per model, lowering it for models robust under sparse attention or raising it for sensitive workloads (e.g., needle-in-a-haystack).
These adjustments may let a request exceed its fair bandwidth share, a cost \pname{} accepts to reduce scoring overhead and preserve output quality.

\algtext*{EndIf}         
\algtext*{EndFunction}
\begin{algorithm}[t]
\scriptsize
\caption{\small Bandwidth-Aware Retrieval Budget Computation}
\label{alg:budget}
\begin{algorithmic}[1]
\Require request $r$ with $n\_tok_{\text{new}}$ new and $n\_tok_{\text{ctx}}$ context tokens
\Require maximum network BW on each node $BW_{host}$ and $BW_{jbof}$ 
\Require set of concurrent requests on each node $R_{host}$ and $R_{jbof}$ 
\Require per-layer compute slack $\Pi$ and budget floor $f$ for model $m$
\Statex \vspace{-7pt}
\Function{ComputeBudget}{$r$}
    \Statex \hspace{0.9em} \Comment{How much bandwidth this request needs to fetch the full context}
    \State $t_{\text{slack}} \gets \Pi[m, n\_tok_{\text{new}}, n\_tok_{\text{ctx}}]$ \hspace{-0.2em} \Comment{time available to stream data}
    \State $d_r \gets \text{kv\_bytes\_per\_layer}(r) \mathbin{/} t_{\text{slack}}$ \hspace{-0.2em} \Comment{BW to avoid GPU stalls}
    \Statex \hspace{0.9em} \Comment{Determine how much bandwidth this request can get} 
    \State $BW\_share_{host} \gets BW_{host} \cdot d_r \mathbin{/} \textstyle\sum_{r' \in R_{host}} d_{r'}$ 
    \State $BW\_share_{jbof} \gets BW_{jbof} \cdot d_r \mathbin{/} \textstyle\sum_{r' \in R_{jbof}} d_{r'}$ 
    \State $supply \hspace{-.2em} \gets \hspace{-.2em}\min(BW\_share_{host}, BW\_share_{jbof})$ \hspace{-0.9em} \Comment{BW bottleneck}
    \Statex \hspace{0.9em} \Comment{Convert to a retrieval budget}
    \State $budget \gets supply \mathbin{/} d_r$ \hspace{-0.2em} \Comment{how much of the context we can fetch}
    \If{$budget > 0.95$}
    \State \Return $1.0$ \hspace{-0.2em} \Comment{overhead of scoring outweighs savings}
    \ElsIf{$budget < f$}
    \State \Return $f$ \hspace{-0.2em} \Comment{apply floor to preserve output quality}
\EndIf
\State \Return $budget$
\EndFunction
\end{algorithmic}
\vspace{-0.8ex}
\end{algorithm}

\vspace{-0.5ex}
\subsubsection{Selective Retrieval Algorithm}
\label{subsubsec:scoring}
\vspace{-0.5ex}

Given the retrieval budget, \pname{} selects which context to retrieve.
The selection should keep scoring lightweight on the SmartNIC's cores and produce reads large enough to saturate the SSD bandwidth.
Per-token selection would do neither, so, as in Quest~\cite{quest}, \pname{} groups consecutive tokens into pages, and scores and selects each page as a whole. 
Larger pages mean larger reads but coarser selection, which may include less-relevant tokens. %
We therefore set the default page size to 16 tokens, the smallest that keeps reads large enough to saturate the SSDs.

\pname{} scores each page against a query vector with a compact key summary adapted from Quest: the element-wise minimum and maximum of the page's key vectors.
Multiplying each query element by whichever summary element gives the larger product and summing the results bounds the query's dot product with any key in the page, the highest attention score the page could obtain.
This bound serves as the page's importance score without reading the KV vectors.

Quest, however, scores each page against every query vector, which a GPU parallelizes but the SmartNIC's cores cannot afford.
Each token has one query vector per head (32 in Qwen3-30B-A3B). Unlike Quest, \pname{} also scores during prefill, where every input token contributes its own, multiplying the scoring count by the input length.

To reduce this cost, \pname{} mean-pools the query vectors into one vector per KV head, averaging across token positions and query heads within each GQA group. This reduces per-page scoring from once per query head per token to once per KV head.
The pooled tokens and heads all attend over the same KV vectors, so one ranking per KV head is already the finest granularity retrieval can act on.
Moreover, nearby tokens~\cite{h2o,snapkv} and query heads within a group~\cite{sixteenheads2019michel,chai2024agarwal} typically attend to similar pages, so the pooled vector ranks pages much as individual scoring would.

With one pooled query vector per KV head, \pname{} scores every page on the SmartNIC, sums the per-head scores into one score per page, and fetches the highest-scoring pages within the budget. 
A single selection across KV heads also helps keep reads large, since each read then covers every head's pages.
By default, \pname{} scores every sixth layer and reuses its selection for the next five layers, which typically attend to similar tokens, amortizing the scoring overhead.

\subsection{Integrating \pname{} into the LLM Serving Stack}
\label{subsec:api}

\begin{figure}[t]
    \centering
    \includegraphics[trim=0 0 0 0,clip,width=0.95\linewidth]{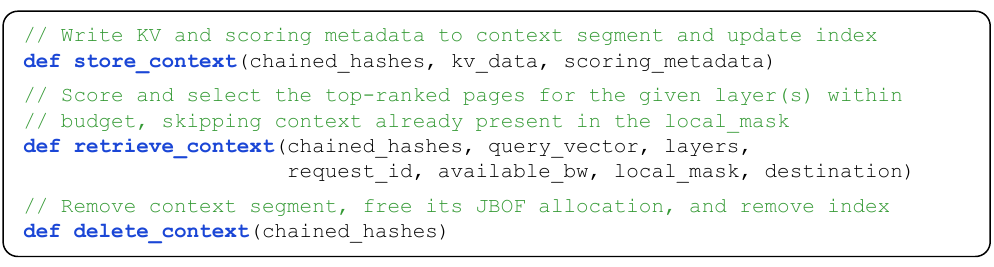}
    \vspace{-3ex}
    \caption{\pname{} APIs.}
    \label{fig:apis}
\end{figure}

\pname{} exposes a unified interface for extending serving engines' prefix cache with remote storage, following the distributed KV cache abstractions of engines such as vLLM~\cite{vllm} and SGLang~\cite{sglang} (Figure~\ref{fig:apis}).
Each call identifies context by the engine's chained hashes.
\pname{} matches a request's chained hashes against the stored prefixes and reports the longest match to the engine.

\begingroup\setlength{\parskip}{0pt} %
\noindent\textul{\texttt{store\_context()}}, called when the engine evicts blocks that \pname{} has not yet stored, writes their KV data and scoring metadata to segments and indexes them ($\S$\ref{subsubsec:ops}).
The host computes the metadata at eviction, so neither the write nor the metadata computation is on the inference critical path.

\noindent\textul{\texttt{retrieve\_context()}} is called at each scored layer with the layer's query vectors mean-pooled into one \texttt{query\_vector} per KV head.
It selects the highest-scoring KV pages for one or more consecutive layers within the retrieval budget and transfers them to the GPU via RDMA.
It also takes \texttt{available\_bw} for the budget, \texttt{request\_id} for the JBOF Tracker, and \texttt{local\_mask} of GPU-resident blocks to skip.
Once a layer's pages arrive, the engine adds them to its block table and computes attention over the local and retrieved context.

\noindent\textul{\texttt{delete\_context()}}, called when the engine expires a context, decrements its segments' reference counts, freeing unreferenced segments and index entries.
Appendix~\ref{app:workflow} traces a context through these three calls end to end.
\par\endgroup

\subsection{Implementation}
\label{subsec:implt}

\noindent
\textul{Storage implementation.}
\pname{}'s storage system ($\sim$18K lines of C++) runs request dispatch, execution, SSD I/O, and RDMA transfers on dedicated threads.
Data-path buffers come from preallocated hugepage pools mapped for SPDK DMA and RDMA, so KV data move from the SSDs to the network without extra copies, allocations, or memory registration on the critical path.

\noindent
\textul{Compute integration.}
\pname{} integrates with vLLM v1~\cite{vllm} through a custom KV-transfer connector ($\sim$12K lines of Python).
At setup, the connector registers vLLM's KV cache buffers for GPUDirect RDMA, so the S-JBOF's writes land directly in the GPU's KV cache.
A hook at each scored layer issues \texttt{retrieve\_context()}, and a per-layer completion flag gates the block-table update for the attention kernel (e.g., FlashAttention~\cite{flashattention} or Triton~\cite{triton}).
A background worker computes the scoring metadata for \texttt{store\_context()}.

\section{Evaluation}
\label{sec:eval}

\subsection{Experimental Setup}
\label{subsec:evalsetup}

\noindent
\textbf{Testbed.}
Our testbed runs \pname{} on an NVIDIA BlueField-2 (BF2)~\cite{bf2} with 8 ARM A72 cores and 16 GB of DRAM.
The storage node hosts four 2 TB Samsung 990 Pro NVMe SSDs~\cite{990pro}.
Because they are not directly attached to the BF2, \pname{} reaches them through NVMe-oF over RDMA, with SPDK (v26.01)~\cite{spdk} as the initiator on the ARM cores.
The compute node (2$\times$ NVIDIA H100 NVL GPUs~\cite{h100}, 2$\times$ AMD EPYC 9334 CPUs, and 1.5 TB of DDR5 DRAM) connects to the storage node over 100 Gbps InfiniBand.

We use three models that span a range of per-layer KV sizes and compute overheads. %
Mistral-Small-24B attends over the full context at every layer.
Qwen3-30B-A3B does the same but, as a mixture-of-experts (MoE) model activating only 3B of its 30B parameters per token, has a lower compute-to-memory ratio than a non-MoE model of its size.
In Gemma-3-27B, five of every six layers attend over only a 1024-token window, needing less KV data.

Unless otherwise specified, we use \pname{}'s defaults: a 0.1 budget floor and rounding to full retrieval above 0.95 (\S\ref{subsubsec:onlinebudget}), 16-token pages and 512-token segments (\S\ref{subsubsec:layout}), and scoring every 6 layers with selections reused for layers in between (\S\ref{subsubsec:scoring}).
We use two-way tensor parallelism so that the full context fits in HBM in every configuration, store the KV cache in BF16, %
and spill blocks evicted from HBM to a 128 GB host DRAM buffer, then to \pname{}.

Single-request experiments (\S\ref{subsubsec:eval_ttft}) use synthetic requests with controlled new- and cached-token counts.
All others draw requests from the Mooncake and Qwen-Bailian traces~\cite{mooncake,qwen_bailian}, preserving their prefix-sharing distributions, scaling the mean context length to 32K tokens, and generating 64 output tokens.
We warm the system until retained context exceeds local capacity (HBM and host DRAM) before each end-to-end experiment. Open-loop experiments use Poisson arrivals at a fixed rate.

\newcommand{\basegpuonly}{GPU-Only\xspace}
\newcommand{\baselocalonly}{Local-Only\xspace}
\newcommand{\basefullretrieval}{Full-Retrieval\xspace}
\newcommand{\pnamesparse}{\pname{} (Sparse)\xspace}
\newcommand{\sserve}{ShadowServe\xspace}

\noindent
\textbf{Baselines.}
We compare against four baselines that share \pname{}'s hardware along with two \pname{} variants.
\begin{itemize}[topsep=0pt,partopsep=0pt,leftmargin=*]
\item\underline{\protect\basegpuonly.} 
Keeps context only in HBM and recomputes it on reuse after eviction.

\item\underline{\protect\baselocalonly.}
Adds host DRAM as a second tier, recomputing context evicted from DRAM on reuse.

\item\underline{\protect\basefullretrieval.} 
Adds the S-JBOF beneath host DRAM and fetches the full context over the network on reuse, representing current context storage systems.

\item\underline{\protect\pname.} 
Uses \basefullretrieval{}'s tiers but retrieves selectively within the budget during prefill, then fetches the rest incrementally during decode, overlapped with GPU compute.

\item\underline{\protect\pnamesparse.} 
Retrieves the selected subset during prefill at a fixed 0.2 budget, and decodes over only that subset, reducing the per-request context footprint.

\item\underline{\protect\sserve~\cite{shadowserve}.} 
Stores quantized, compressed KV data to cut traffic, then decompresses and dequantizes them on a compute-node SmartNIC. %
\end{itemize}

\vspace{-1ex}
\subsection{Improved End-to-End Performance}
\label{subsec:eval_perf}
\vspace{-0.4ex}

\begin{figure}[t]
    \centering
    \includegraphics[trim=0 0 0 0.2ex,clip,width=0.83\linewidth]{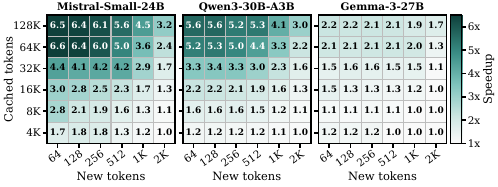}
    \vspace{-2.9ex}
    \caption{\pname{}'s speedup in TTFT over \basefullretrieval{}.}
    \label{fig:ttft}
\end{figure}

\textbf{TTFT Reduction.}
\label{subsubsec:eval_ttft}
\pname{} reduces TTFT by up to 6.6$\times$ over \basefullretrieval{} by sizing each layer's transfer to fit within the GPU's compute slack, so the GPU rarely idles waiting for context. %
Figure~\ref{fig:ttft} shows the speedup across new and cached token counts for all three models. %
For each configuration, we load a request's context onto the \pname{} node, warm the system, and report the median TTFT over 10 requests.

The speedup grows with context length and shrinks with more new tokens, following the bandwidth demand in Figure~\ref{fig:kv_bandwidth_heatmap}.
\basefullretrieval{} stalls wherever demand exceeds the link, whereas \pname{}'s transfer is sized to fit the slack.
At the longest contexts, the speedup flattens because the budget reaches its 0.1 floor and \pname{}'s transfer, like \basefullretrieval{}'s, grows with context length. %
These gains come from reducing GPU stalls: at a 128K-token context with 64 new tokens, \basefullretrieval{} leaves the GPU stalled for 92\% of TTFT waiting for KV data, a stall \pname{} cuts to 53\% (Appendix~\ref{app:stalls}).

\newcommand{\baselocalcontext}{Local-Context\xspace}

\begin{figure}[t]
    \centering
    \includegraphics[trim=0 0 0 0.2ex,clip,width=0.9\linewidth]{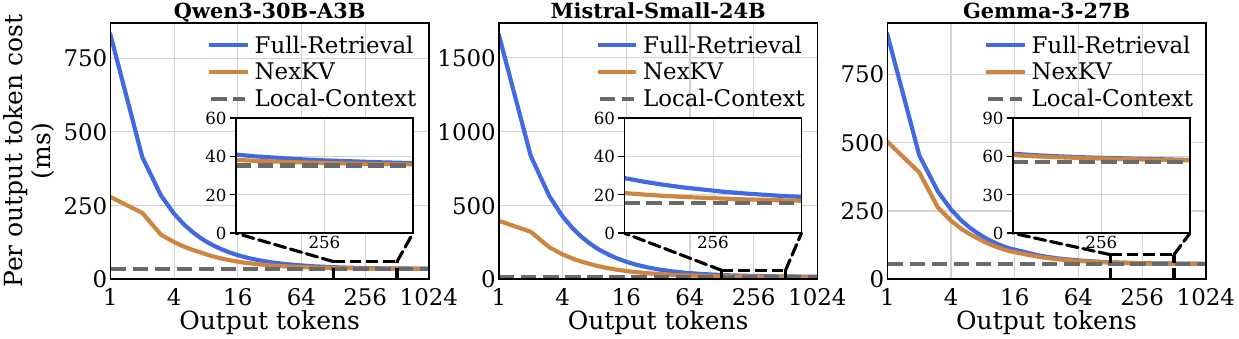}
    \vspace{-3.3ex}
    \caption{Time per output token for all models.}
    \label{fig:tpot}
\end{figure}

\textbf{TPOT under Decode-Time Retrieval.}
\label{subsubsec:eval_tpot}
\pname{} adds negligible steady-state overhead to TPOT because it concentrates its cost in the early decode steps. 
Figure~\ref{fig:tpot} shows TPOT, total decode time divided by output tokens, against output length for all three models. We compare \basefullretrieval{} and \pname{} against \baselocalcontext{}, in which the entire context is in HBM and TPOT is purely the decode latency.

The transfer cost is amortized over output tokens, so the overhead is largest for short outputs.
\pname{}'s overhead is smaller than \basefullretrieval{}'s and diminishes sooner because selective retrieval better overlaps GPU compute with the context transfer. %
At 128 output tokens, \pname{}'s TPOT is 3.6\% and 5.0\% above \baselocalcontext{} for Qwen3-30B-A3B and Gemma-3-27B, respectively.
For Mistral-Small-24B, whose larger per-layer KV takes longer to transfer relative to its decode step, the gap is 17.2\%. 
Averaged over the three models, \pname{} is within 8.5\% of \baselocalcontext{} at 256 tokens.
Once the context transfer completes, \pname{} decodes over local context, eventually matching \baselocalcontext{}.

\label{subsubsec:eval_tput}
\begin{figure}[t]
    \centering
    \includegraphics[trim=0 0 0 0.8ex,clip,width=0.9\linewidth]{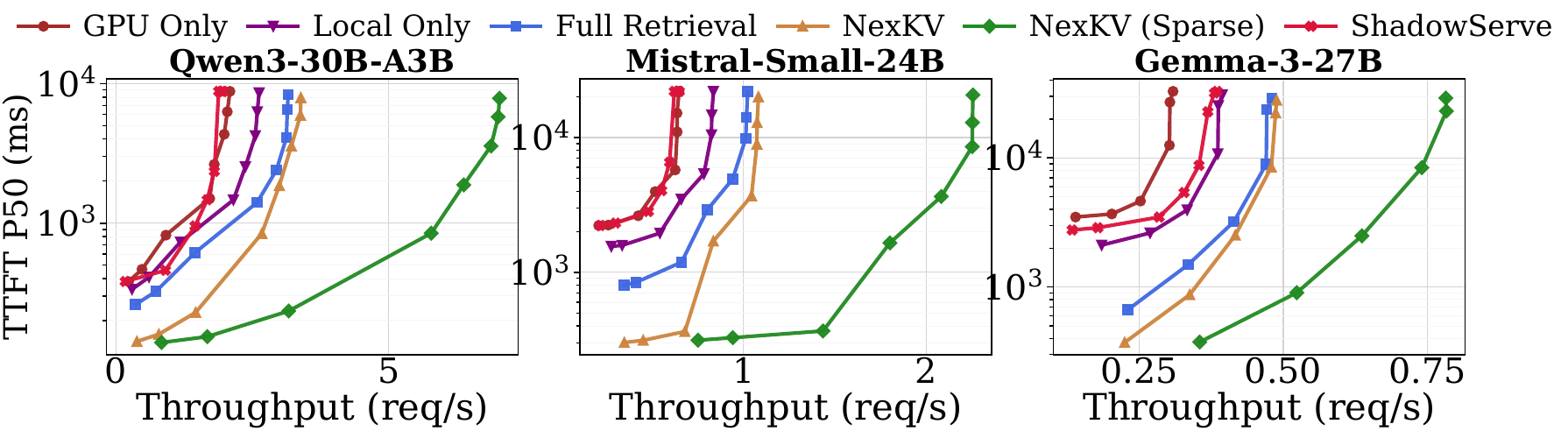}
    \vspace{-3.3ex}
    \caption{Load-latency curves for all three models.}
    \label{fig:ttft_loadlatency}
\end{figure}

\textbf{Impact on Throughput.}
\pname{} achieves the lowest TTFT compared to configurations that decode over full context, and \pnamesparse{} achieves the highest throughput. 
In Figure~\ref{fig:ttft_loadlatency}, we sweep the request rate until throughput saturates.

\basegpuonly{} and \baselocalonly{} are limited by capacity: the working set exceeds HBM and host DRAM, so both recompute evicted context often, which lengthens TTFT and spends GPU time that could serve requests.
\basegpuonly{} therefore has the highest TTFT and lowest saturated throughput, while \baselocalonly{}'s DRAM tier lowers TTFT by up to 1.7$\times$ and raises throughput by up to 1.3$\times$ over \basegpuonly{}.
  
\basefullretrieval{} lowers TTFT by up to 3.2$\times$ and raises throughput by up to 1.2$\times$ over \basegpuonly{}.
\sserve{}'s decompression pipeline moves $\sim$6$\times$ the memory traffic of the retrieved data, saturating the BF2's memory bandwidth at $\sim$1.1 GB/s of network throughput. 
Remote retrieval can be slower than recomputation.
Even BlueField-4's 2.5:1 memory-to-network bandwidth ratio~\cite{bf4_mem_bw} ($\S$\ref{subsec:eval_scalability}) is insufficient for \sserve{} to saturate the network.

\pname{} lowers TTFT by up to 2.7$\times$ over \basefullretrieval{} while saturating at similar throughput: both eventually decode over the full context, so they support the same batch sizes.
\pnamesparse{} decodes over the retrieved subset, shrinking each request's footprint by up to 5$\times$ at the fixed 0.2 budget.
The smaller footprint allows larger batches, raising throughput by up to 2.1$\times$ over \pname{} and 2.7$\times$ over \basegpuonly{}.

\vspace{-0.6ex}
\subsection{Preserving Inference Quality}
\label{subsec:eval_acc}
\pname{}'s selective retrieval loses at most 5.7 percentage points of accuracy relative to full-context attention (Dense) at its default 0.1 budget floor across all three benchmarks and models. 
We evaluate the output quality with \pname{} using the GSM8K~\cite{gsm8k}, MMLU~\cite{mmlu}, and RULER~\cite{ruler} benchmarks.
GSM8K and MMLU test reasoning over short few-shot prompts. %
RULER spans contexts up to 128K tokens. 
Its needle-in-a-haystack tasks are the hardest case for selective retrieval because only a few tokens in a long context are relevant, and missing them can sharply lower the accuracy.

\pname{} stays within 5.7 points of Dense on GSM8K and MMLU (Appendix~\ref{app:gsm8k}).
Because these prompts are short, budgets below 0.1 retrieve too few tokens to answer reliably, so we evaluate budgets of 0.1--0.5.
At 0.5, \pname{} is within 2.7 points of Dense for every model on both datasets. 
At 0.1, the gap is at most 5.7 points (Qwen3 on MMLU).

\begin{table}[t]
\centering
\scriptsize
\setlength{\tabcolsep}{2.7pt}
\renewcommand{\arraystretch}{0.90}
\setlength{\aboverulesep}{0.1ex}
\setlength{\belowrulesep}{0.1ex}
\setlength{\defaultaddspace}{0.7ex}

\vspace{-3ex}
\caption{Accuracy over the 13 RULER tasks.}
\label{tab:ruler}

\begin{tabular}{lcccccccccc}
\toprule
& & \multicolumn{3}{c}{Mistral-Small}
  & \multicolumn{3}{c}{Qwen3}
  & \multicolumn{3}{c}{Gemma-3} \\
\cmidrule(lr){3-5}\cmidrule(lr){6-8}\cmidrule(lr){9-11}
Config & Budget
& 32K & 64K & 128K
& 32K & 64K & 128K
& 32K & 64K & 128K \\
\midrule
Dense  & 1.00    & 92.5 & 87.7 & 78.5 & 91.9 & 89.8 & 88.0 & 87.2 & 78.7 & 65.5 \\
\addlinespace
& 0.20  & 88.8 & 84.7 & 76.2 & 89.2 & 87.8 & 85.0 & 86.2 & 76.2 & 64.0   \\
\pname{} & 0.10  & 87.8 & 83.0 & 74.5 & 87.6 & 86.7 & 83.4 & 84.5 & 74.9 & 62.7   \\
& 0.05  & 83.9 & 78.5 & 69.2 & 82.9 & 81.3 & 80.2 & 82.3 & 73.5 & 60.4   \\
\addlinespace
& 0.20   & 91.2 & 85.8 & 76.5 & 90.1 & 88.5 & 86.1 & 86.4 & 76.9 & 64.6 \\
Quest & 0.10   & 90.9 & 84.9 & 74.9 & 89.1 & 87.1 & 84.9 & 84.9 & 75.9 & 63.4 \\
& 0.05   & 90.1 & 83.1 & 73.2 & 85.3 & 84.7 & 83.5 & 83.8 & 75.1 & 62.8 \\
\bottomrule
\end{tabular}
\end{table}

\begin{table}[t]
\centering
\scriptsize
\renewcommand{\arraystretch}{0.90}
\setlength{\aboverulesep}{0.1ex}
\setlength{\belowrulesep}{0.1ex}

\vspace{-2ex}
\caption{Cost efficiency (goodput/\$, normalized to \basegpuonly{}) of context memory options on Qwen3-30B-A3B.}
\label{tab:cost-efficiency}

\begin{tabular}{@{\hspace{6pt}}l l r r r@{\hspace{6pt}}}
\toprule
\textbf{Config} & \textbf{Components}
& \textbf{Cost (\$)} & \textbf{Goodput} & \textbf{Cost eff.} \\
\midrule
\basegpuonly{} & 2$\times$H100 server
& \$79,931 & 0.52 & 1.00$\times$ \\

\specialrule{\lightrulewidth}{0.5ex}{0.5ex}
DRAM-128 & + 128\,GB DRAM
& \$84,140 & 0.85 & 1.55$\times$ \\
DRAM-256 & + 256\,GB DRAM
& \$88,349 & 0.89 & 1.55$\times$ \\
DRAM-512 & + 512\,GB DRAM
& \$96,767 & 0.91 & 1.45$\times$ \\

\specialrule{\lightrulewidth}{0.5ex}{0.5ex}
\pname{}-Only & + BF2 + 8\,TB SSDs
& \$85,007 & 0.93 & 1.68$\times$ \\

\specialrule{\lightrulewidth}{0.5ex}{0.5ex}
\pname{}-128 & + 128\,GB DRAM
& \$89,216 & 1.10 & 1.90$\times$ \\
\pname{}-256 & + 256\,GB DRAM
& \$93,425 & 1.15 & 1.89$\times$ \\
\pname{}-512 & + 512\,GB DRAM
& \$101,843 & 1.18 & 1.78$\times$ \\
\bottomrule
\end{tabular}
\end{table}

Table~\ref{tab:ruler} reports RULER accuracy at fixed budgets of 0.05--0.2, averaged over its 13 tasks. 
At 0.1, \pname{} stays within 5 points of Dense for every model and context length. %
At 0.05, the gap is within $\sim$5 points for Gemma-3 but widens to 7.8--9.3 points for the other models. 
We therefore default the budget floor to 0.1.

We also compare against Quest, from which \pname{}'s page scoring is adapted. 
Because Quest scores each page per query head, we take each page's maximum score across heads and keep the top pages until the budget is exhausted.
Despite scoring each page with one mean-pooled query vector per KV head rather than per query head, \pname{} stays within $\sim$3 points of Quest at the 0.1 and 0.2 budgets. 
The gap widens only at 0.05, by up to 6 points, where per-head scoring can identify the relevant context better than pooling.

\vspace{-0.8ex}
\subsection{Improved Cost Efficiency}
\label{subsec:eval_cost}
\vspace{-0.5ex}

\pname{} paired with a small DRAM tier delivers the highest goodput per dollar of the configurations we price, 1.9$\times$ that of \basegpuonly{} on Qwen3-30B-A3B, shown in Table~\ref{tab:cost-efficiency}.
We price each configuration as a single serving node from public list prices, charging each tier only for what it adds (Appendix~\ref{app:pricing}).
\pname{}-Only forgoes host DRAM and offloads context directly to the S-JBOF.

Cost efficiency is \emph{goodput per dollar} of total node cost, relative to \basegpuonly{}, where goodput is the highest request rate at which 90\% of requests meet a 4-second TTFT SLO~\cite{distserve}. 
All listed configurations raise goodput, since retrieving offloaded context beats recomputing it ($\S$\ref{subsubsec:eval_tput}), but they differ in goodput per added dollar.
Because a small DRAM tier captures the hottest context, further capacity caches colder data: growing the tier from 128 to 512 GB raises goodput only from 0.85 to 0.91 req/sec, while its cost efficiency falls from 1.55$\times$ to 1.45$\times$.

\pname{}-Only reaches 1.68$\times$: at a cost similar to DRAM-128, it exceeds even DRAM-512's goodput because its 8 TB of flash retains far more context and selective retrieval keeps each fetch within the SLO despite the limited network bandwidth.
\pname{}-128 reaches 1.9$\times$ cost efficiency (2.1$\times$ \basegpuonly{}'s goodput) by serving hotter data from DRAM and colder data from flash. 
As with DRAM alone, scaling this DRAM tier shows diminishing returns.

\vspace{-0.9ex}
\subsection{Scalability}
\vspace{-0.4ex}
\label{subsec:eval_scalability}
\begin{figure}[t]
    \centering
    \includegraphics[width=0.62\linewidth]{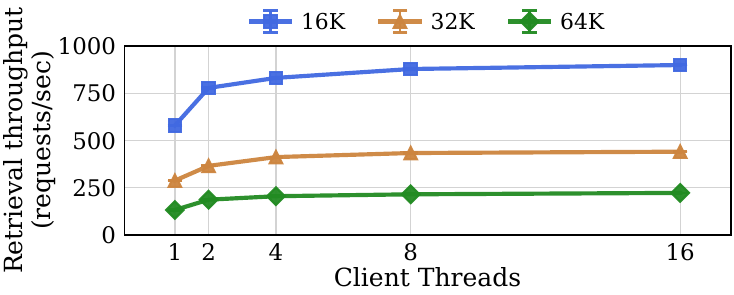}
    \vspace{-3ex}
    \caption{Retrieval throughput scalability on the BF2.}
    \label{fig:eval_scalability}
\end{figure}
\pname{}'s retrieval throughput scales with the number of concurrent clients until the SmartNIC's memory bandwidth saturates (Figure~\ref{fig:eval_scalability}).
We measure it in requests per second for 16K-, 32K-, and 64K-token contexts on all models at the 0.1 floor, warming the server with 5K requests and reporting the median of 5 runs.
On the BF2, throughput flattens at 8 clients, where the ARM cores are underutilized and the link carries only $\sim$5.5 GB/s of its 12.5 GB/s capacity.
The bottleneck is the SmartNIC's memory bandwidth, a known BF2 and BF3 limitation~\cite{offpath,shadowserve}: \pname{} writes each KV byte into SmartNIC memory once and reads it once before transmission, so it needs memory bandwidth twice its network bandwidth.
The BlueField-4's 2.5:1 memory-to-network ratio~\cite{bf4_mem_bw} covers this 2:1 requirement. Projecting our measured overheads onto the BlueField-4 gives 13.5K, 6.7K, and 3.4K requests/sec for the same contexts at 64 clients (Appendix~\ref{app:scalability}).

\vspace{-0.6ex}
\subsection{Overhead Sources}
\label{subsec:eval_breakdown}
\vspace{-0.5ex}

\noindent
\textbf{Serving Engine Overheads.}
\pname{} adds little overhead on the compute node (Table~\ref{tab:overhead-breakdown}, GPU), measured by instrumenting vLLM. 
The distributed index lookup that checks whether a request's context is stored on a \pname{} node 
costs one network round trip plus an index lookup, 25.6\,$\mu$s, and is executed off the inference critical path.
The two per-layer additions, mean-pooling the query vectors at each scored layer and updating the sparse block table for the attention kernel, take under 60\,$\mu$s together, negligible against the milliseconds of per-layer compute at 32K tokens.

\begin{table}[t]
\centering
\scriptsize
\setlength{\tabcolsep}{0pt}
\renewcommand{\arraystretch}{0.95}
\setlength{\extrarowheight}{0pt}
\setlength{\aboverulesep}{0.3ex}
\setlength{\belowrulesep}{0.3ex}
\vspace{-3ex}
\caption{\pname{} operation breakdown (single thread).}
\label{tab:overhead-breakdown}
\begin{tabular}{@{}
  >{\raggedright\arraybackslash}p{0.34\columnwidth}
  @{\hspace{0.01\columnwidth}}
  >{\raggedleft\arraybackslash}p{0.13\columnwidth}
  @{\hspace{0.04\columnwidth}}
  >{\raggedright\arraybackslash}p{0.34\columnwidth}
  @{\hspace{0.01\columnwidth}}
  >{\raggedleft\arraybackslash}p{0.13\columnwidth}
@{}}
\toprule
\textbf{GPU operation} &
\makebox[\linewidth][r]{\textbf{Latency (p50)}} &
\textbf{READ operation} &
\makebox[\linewidth][r]{\textbf{Latency (p50)}} \\
\midrule
Distributed Index Lookup & 25.6\,$\mu$s &
Index lookup & 5.45\,$\mu$s \\

Sparse block table update & 16.1\,$\mu$s &
Summary read (SSD miss) & 428.6\,$\mu$s \\

Q vector mean-pool & 42.6\,$\mu$s &
Summary read (cache hit) & 2.88\,$\mu$s \\

& & Scoring & 566.5\,$\mu$s \\
\midrule
\textbf{WRITE operation} &
\makebox[\linewidth][r]{\textbf{Latency (p50)}} &
\textbf{DELETE operation} &
\makebox[\linewidth][r]{\textbf{Latency (p50)}} \\
\midrule
Index insert (per segment) & 78\,ns &
Index deletion (per segment) & 133\,ns \\

Index insert (per context) & 1.20\,$\mu$s &
Index deletion (per context) & 2.04\,$\mu$s \\

Segment allocation & 870\,ns &
Segment free + coalescing & 2.09\,$\mu$s \\
\bottomrule
\end{tabular}
\end{table}

\noindent
\textbf{SmartNIC Overheads.}
To isolate \pname{}'s operations, we issue requests from a standalone client, and report single-thread median latency over 5K requests (Table~\ref{tab:overhead-breakdown}).
Summary reads and scoring dominate, and both grow with context length because each request reads and scores the summaries for its full stored context.
A segment's summaries for all scored layers arrive in one I/O ($\S$\ref{subsubsec:layout}) and stay cached in SmartNIC DRAM, so only the first scored layer pays the SSD read (429\,$\mu$s) and later layers hit the cache (3\,$\mu$s).
Scoring takes 566.5\,$\mu$s per scored layer at 32K tokens.
Index and segment updates cost only a few microseconds per context.

\vspace{-0.5ex}
\section{Discussion}
\label{sec:discuss}
\vspace{-0.3ex}

In this paper, we focus on context memory management without local SSD caching for three reasons.
First, existing production deployments already operate at a scale that process over 100 billion tokens daily and maintain petabytes of context~\cite{mooncake,deepinfer2026}. The working set far exceeds local SSD capacity and must be offloaded to a larger remote tier for better reuse.
Second, local reuse benefits only requests that execute on the same compute node.
A later request routed elsewhere must locate it across the nodes and transfer it, or rely on copies kept on several nodes~\cite{mooncake}, which complicates lookup and scheduling or consumes extra capacity.
A shared remote tier needs none of this, as any node can serve any context without such coordination. Third, disaggregated storage architecture has become a standard setting in modern hyperscale data centers. There is a growing demand to investigate the context memory management within this setting. 

Note that \pname{} is still compatible with local SSD caching, where it is added as a tier between DRAM and the S-JBOF, similar to existing systems~\cite{sglang_hicache,lmcache,dynamo_kvbm,mooncake}.
Contexts are stored to remote S-JBOF only after they are evicted from local SSDs, typically by policies such as LRU.
When serving each request, the engine first looks up its prefix in HBM, host DRAM, and the local SSD, loads the matched context in full, then queries the S-JBOF only for the remaining unmatched context.
This does not require changes to the S-JBOF implementation in \pname{}. We would like to examine the impact of having local SSD caching as future work. 

\vspace{-0.5ex}
\section{Related Work}
\label{sec:related}
\vspace{-0.3ex}

\noindent
\textbf{Remote Context Memory Storage.}
Mooncake~\cite{mooncake},
LMCache~\cite{lmcache}, SGLang-HiCache~\cite{sglang_hicache}, and NVIDIA Dynamo KVBM~\cite{dynamo_kvbm} add hierarchical KV cache tiers across host memory, local disks, and remote storage to serving engines. 
NVIDIA's CMX platform~\cite{cmx,icms,blocksandfiles_icms} builds a context memory tier on S-JBOFs. 
All manage storage from the compute nodes and retrieve context in full, whereas \pname{} manages and selects context on the SmartNIC within the available bandwidth.

\noindent
\textbf{Selective KV Retrieval.}
Quest~\cite{quest} and InfiniGen~\cite{infinigen} score KV pages against the query and select top-ranked ones,
RetrievalAttention~\cite{retrievalattention} and MagicPIG~\cite{magicpig} find relevant keys with nearest-neighbor search and locality-sensitive hashing,
and ShadowKV~\cite{shadowkv} selects via a low-rank key cache.
All of them score KV on CPUs or GPUs, which S-JBOF lacks.
IMPRESS~\cite{impress} comes closest, loading only important KV from local SSDs, but still scores on GPU.
\pname{} instead scores on the SmartNIC, so only the selected context traverses the network.

\noindent
\textbf{SmartNIC in AI Infrastructure.} 
LEED~\cite{leed} and Gimbal~\cite{gimbal} build general key-value and block storage on S-JBOFs.
SmartNICs also offload network serving~\cite{lynx}, distributed ML scheduling~\cite{conspirator}, and object storage for deep learning~\cite{os2g}.
Closest to \pname{}, ShadowServe~\cite{shadowserve} offloads decompression and dequantization to a SmartNIC to remove GPU-side interference.
All offload an existing function or build general storage, while \pname{} builds a new end-to-end context storage system for the S-JBOF.

\vspace{-0.9ex}
\section{Conclusion}
\label{sec:conc}
\vspace{-0.5ex}

We present \pname{}, an end-to-end context memory storage system for S-JBOFs. 
\pname{} can manage petabyte-scale context within the SmartNIC's limited resources and select the most important context at the storage side within the available bandwidth. 
\pname{} reduces TTFT and improves throughput while preserving output quality, making the S-JBOF a cost-efficient expansion of the context memory tier.

\bibliography{ref}
\bibliographystyle{mlsys2025}

\section*{AI Usage Disclosure}
Generative AI tools were used to facilitate implementation and generate figure-drawing scripts. It also helped with the editorial revision of the paper.

\appendix
\section{Context Segment Size}
\label{app:segsize}
Larger segments waste storage by duplicating shared prefixes (\S\ref{subsubsec:layout}). For example, two 256-token contexts sharing a 128-token prefix have 25\% storage waste with 256-token segments, since each duplicates the prefix in its own segment.
Using 128-token segments would waste nothing, as the prefix forms its own segment, but cost more index entries.
Table~\ref{tab:group_size} reports the storage waste on production traces~\cite{qwen_bailian} for segment sizes of 128 to 2048 tokens.

\begin{table}[H]
\centering
\scriptsize
\setlength{\tabcolsep}{4.5pt}
\renewcommand{\arraystretch}{0.90}
\setlength{\aboverulesep}{0.25ex}
\setlength{\belowrulesep}{0.25ex}

\caption{Storage waste (\%) across production traces for varying context segment sizes.}
\label{tab:group_size}
\begin{tabular}{llrrrrr}
\toprule
\multirow{2}{*}[-0.3ex]{\textbf{Trace}}
& \multirow{2}{*}[-0.3ex]{\textbf{Workload}}
& \multicolumn{5}{c}{\textbf{Segment size (tokens)}} \\
\cmidrule(lr){3-7}
& & \textbf{128} & \textbf{256} & \textbf{512}
  & \textbf{1024} & \textbf{2048} \\
\midrule
Qwen traceA
& Consumer chat
& 1.1\% & 2.5\% & 3.1\% & 8.4\% & 10.5\% \\
Qwen coder
& Code generation
& 0.4\% & 0.9\% & 1.7\% & 3.6\% & 6.4\% \\
Qwen thinking
& Reasoning
& 0.6\% & 1.2\% & 2.0\% & 5.6\% & 14.3\% \\
\bottomrule
\end{tabular}
\end{table}

\section{Index Entry Layout}
\label{app:index}
Table~\ref{tab:trie_node} lists the fields of the Context Index's node and edge entries (\S\ref{subsubsec:indexing}).

\begin{table}[H]
\centering
\scriptsize
\setlength{\tabcolsep}{6pt}
\renewcommand{\arraystretch}{0.90}
\setlength{\aboverulesep}{0.25ex}
\setlength{\belowrulesep}{0.25ex}

\caption{Node (64\,B) and edge entry (16\,B) metadata.}
\label{tab:trie_node}

\begin{tabular*}{\columnwidth}{%
  @{\hspace{8pt}}c@{\hspace{4pt}}l
  @{\extracolsep{\fill}\hspace{12pt}}rl@{\hspace{8pt}}}
\toprule
& \textbf{Field} & \textbf{Size} & \textbf{Description} \\
\midrule
\multirow[c]{6}{*}{%
  \rotatebox[origin=c]{90}{\textit{Node}}}
& \texttt{edge\_data/size/cap}
  & 12\,B & Compressed edge info \\
& \texttt{child\_hash/node[2]}
  & 32\,B & Two inline child slots \\
& \texttt{spill}
  & 8\,B & Hash table for high fanout \\
& \texttt{ref\_count}
  & 4\,B & Contexts using the node \\
& \texttt{write\_cursor}
  & 4\,B & Write progress (leaf only) \\
& \texttt{child\_count + pad}
  & 4\,B & Inline slot occupancy \\
\midrule
\multirow[c]{2}{*}{%
  \rotatebox[origin=c]{90}{\textit{Edge}}}
& \texttt{group\_hash}
  & 8\,B & Segment block hash \\
& \texttt{extent\_info}
  & 8\,B & JBOF address \\
\bottomrule
\end{tabular*}
\end{table}

\section{Context Store Space Management}
\label{app:space}
To keep allocation metadata compact, the Context Store tracks free space as a free list of extents, each a run of 1 MB chunks, allocates first-fit, splitting an extent and reinserting the remainder, and coalesces freed extents with their neighbors.
Because segments, tens to hundreds of MB depending on the model, are tiny relative to the store's petabyte-scale capacity, the free list nearly always holds an extent that fits a whole segment.

\section{End-to-End Workflow}
\label{app:workflow}
We trace a context through \pname{} from its first eviction to its deletion, following the APIs of \S\ref{subsec:api}.

\noindent\textul{Store.}
As the serving engine processes a request, it keeps the generated KV data in its local prefix cache.
When the KV cache manager evicts blocks that \pname{} has not yet stored, the connector issues \texttt{store\_context()} with their chained hashes, KV data, and scoring metadata, the element-wise minimum and maximum of each page's key vectors (\S\ref{subsubsec:scoring}).
A background worker computes the metadata on the host, so both the write and the metadata computation stay off the inference critical path.
On the S-JBOF, the Context Manager walks the Context Index with the chained hashes to find segments already stored and increments their reference counts.
For new suffixes, it allocates segments from the free list, writes their KV data and scoring metadata into the KV and summary regions (\S\ref{subsubsec:layout}), and adds the segments to the index (\S\ref{subsubsec:ops}).

\noindent\textul{Retrieve.}
When a later request arrives, the connector sends the request's chained hashes to the S-JBOF, which reports the longest stored prefix to the scheduler, and the scheduler skips prefill for the matched tokens.
At each scored layer (every sixth by default), a hook mean-pools the layer's query vectors into one per KV head and marks the blocks already resident in GPU memory in \texttt{local\_mask}.
The Host Bandwidth Demand Tracker records the request's bandwidth demand, the size of one layer's remotely stored KV pages divided by the request's profiled compute slack, and returns the request's share of the compute node's link (\S\ref{subsubsec:onlinebudget}).
The connector then dispatches \texttt{retrieve\_context()} with the chained hashes, the pooled query vectors, the share, the request ID, and the mask.
On the S-JBOF, the Context Manager resolves the chained hashes to segment base addresses with one index walk and reads each segment's summary pages in a single I/O (\S\ref{subsubsec:ops}).
The JBOF Bandwidth Demand Tracker records the same demand under the request ID, takes the smaller of the host's share and its own, and divides it by the demand to obtain the retrieval budget (Algorithm~\ref{alg:budget}).
The Context Selector scores every page outside \texttt{local\_mask} against the pooled query vectors using the summaries, sums the per-head scores into one score per page, and selects the highest-scoring pages within the budget (\S\ref{subsubsec:scoring}).
Because KV data are grouped by layer within each segment, the Context Manager computes each selected page's SSD address from its segment's base address, layer number, and page number.
It reads the pages into preallocated hugepage buffers and writes them into the GPU's KV cache over GPUDirect RDMA, with no copies or memory registration on the critical path.
When the per-layer completion flag signals that the transfer has finished, the connector adds the fetched pages to the request's block table, and the attention kernel computes over the local and retrieved context together.
For the following layers that reuse this selection, the S-JBOF streams their pages without a new scoring round trip, overlapping the transfers with the GPU's computation.

\noindent\textul{Delete.}
When the serving engine expires a context, the connector issues \texttt{delete\_context()} with the context's chained hashes.
The Context Manager walks the context's index path, decrementing each node's reference count, removes nodes whose count reaches zero, returns their extents to the free list, and merges any node left with a single child into a compressed edge (\S\ref{subsubsec:ops}).

\section{GPU Stalls During Prefill}
\label{app:stalls}
\begin{figure}[H]
    \centering
    \includegraphics[width=0.64\linewidth]{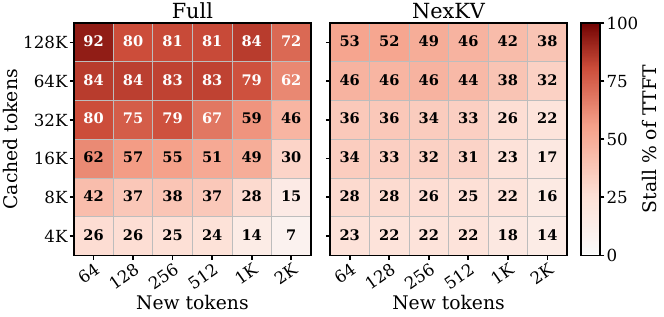}
    \caption{Compute stalls during prefill for Qwen3-30B-A3B.}
    \label{fig:ttft_stalls}
    \vspace{1ex}
\end{figure}
The TTFT gains in \S\ref{subsec:eval_perf} come from reducing GPU stalls.
Figure~\ref{fig:ttft_stalls} reports the fraction of TTFT the GPU spends stalled waiting for KV data for Qwen3-30B-A3B.
Under \basefullretrieval{}, each layer's transfer time exceeds the compute slack, so the GPU stalls for most of a long prefill:
at a 128K-token context with 64 new tokens, stalls account for 92\% of TTFT.
The stall fraction mirrors the speedup pattern in Figure~\ref{fig:ttft}: \pname{}'s gains are largest where \basefullretrieval{} stalls worst, and \pname{} cuts the stall fraction at 128K tokens to 53\%.

\section{GSM8K and MMLU Accuracy}
\label{app:gsm8k}
Table~\ref{tab:gsm8k_mmlu} reports \pname{}'s accuracy on GSM8K and MMLU at fixed budgets (\S\ref{subsec:eval_acc}).
\begin{table}[H]
\centering
\scriptsize
\setlength{\tabcolsep}{4pt}
\renewcommand{\arraystretch}{0.90}
\setlength{\aboverulesep}{0.25ex}
\setlength{\belowrulesep}{0.25ex}
\caption{GSM8K and MMLU accuracy at fixed budgets $b$.}
\label{tab:gsm8k_mmlu}
\begin{tabular}{clrrrr}
\toprule
& Model & $b{=}0.1$ & $b{=}0.2$ & $b{=}0.5$ & Dense \\
\midrule
\multirow[c]{3}{*}{%
  \rotatebox[origin=c]{90}{\textit{MMLU}}}
& Mistral-Small-24B & 75.3\% & 75.9\% & 78.5\% & 79.3\% \\
& Qwen3-30B-A3B    & 76.1\% & 77.3\% & 79.1\% & 81.8\% \\
& Gemma-3-27B      & 69.6\% & 70.5\% & 72.1\% & 74.0\% \\
\specialrule{\lightrulewidth}{0.6ex}{0.6ex}
\multirow[c]{3}{*}{%
  \rotatebox[origin=c]{90}{\textit{GSM8K}}}
& Mistral-Small-24B & 86.7\% & 87.4\% & 88.9\% & 89.9\% \\
& Qwen3-30B-A3B    & 91.3\% & 93.5\% & 94.8\% & 96.5\% \\
& Gemma-3-27B      & 91.9\% & 92.7\% & 94.0\% & 94.8\% \\
\bottomrule
\end{tabular}
\end{table}

\section{Pricing of the Cost Study}
\label{app:pricing}
Table~\ref{tab:cost-efficiency} (\S\ref{subsec:eval_cost}) prices each configuration as a single serving node from public list prices.
\basegpuonly{} is the compute node, with two H100 NVL 94~GB GPUs (\$79{,}931~\cite{gpu_server_exxact}).
The DRAM tier adds 128--512 GB (\$32.8/GB~\cite{128gb_dram}).
\pname{} adds a BlueField-2 100~GbE DPU (\$1{,}800~\cite{bluefield2_price}) and four 1.92~TB Samsung PM9A3 NVMe SSDs (\$819 each~\cite{nvme_ssd_price_spike}), datacenter counterparts of the testbed drives, with far more capacity per dollar than DRAM.

\section{Scalability Projection}
\label{app:scalability}
\begin{figure}[H]
    \centering
    \includegraphics[trim=0 0 0 1.4ex,clip,width=0.95\linewidth]{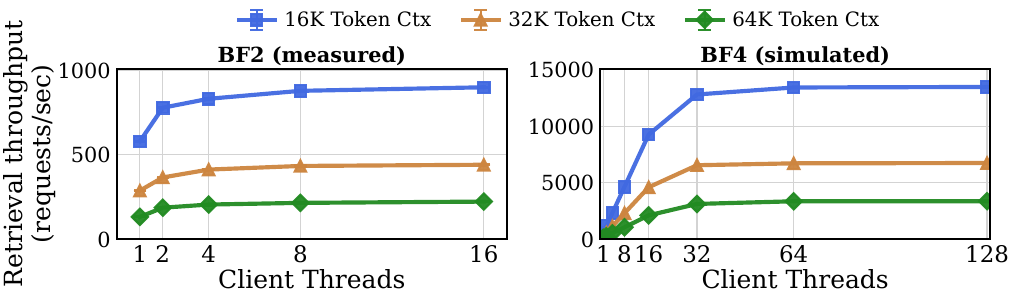}
    \caption{Projected retrieval throughput scalability on the BlueField-4.}
    \label{fig:eval_scalability_bf4}
\end{figure}
The memory bandwidth saturation observed on the BF2 (\S\ref{subsec:eval_scalability}) is not a fundamental limitation in \pname{}'s design.
The BlueField-4 pairs 250 GB/s of memory bandwidth with a 100 GB/s link, a 2.5:1 ratio~\cite{bf4_mem_bw} that supports \pname{}'s 2:1 requirement.
Because the device is not yet available, we project our measured overheads onto the improved hardware and show the simulated results in Figure~\ref{fig:eval_scalability_bf4}.
\pname{}'s throughput keeps scaling to 64 clients, reaching 13.5K, 6.7K, and 3.4K requests/sec for 16K-, 32K-, and 64K-token contexts.

\end{document}